\documentclass[aps,prl,reprint,notitlepage,amsmath,amssymb,floatfix,nolongbibliography,superscriptaddress]{revtex4-2}
\usepackage{graphicx}
\usepackage{etoolbox}

\usepackage{bm}
\usepackage{booktabs}
\usepackage{siunitx}
\usepackage{xcolor}
\usepackage[colorlinks=true,allcolors=black,urlcolor=blue]{hyperref}
\AtBeginEnvironment{thebibliography}{\linespread{1}\selectfont}
\newcommand{\model}{\mbox{SpinGNN-Polar}}
\newcommand{\BFO}{BiFeO$_3$}
\newcommand{\NII}{NiI$_2$}
\newcommand{\GMO}{GdMn$_2$O$_5$}
\begin{document}
\title{Learning Spin-Dependent Polarization for Magnetoelectric Dynamics}
\author{Yang Cheng}
\affiliation{Key Laboratory of Computational Physical Sciences (Ministry of Education), Institute of Computational Physical Sciences, State Key Laboratory of Surface Physics, and Department of Physics, Fudan University, Shanghai, 200433, China}

\author{Hongyu Yu}
\affiliation{Key Laboratory of Computational Physical Sciences (Ministry of Education), Institute of Computational Physical Sciences, State Key Laboratory of Surface Physics, and Department of Physics, Fudan University, Shanghai, 200433, China}

\author{Changsong Xu}
\email[Corresponding author: ]{csxu@fudan.edu.cn}
\affiliation{Key Laboratory of Computational Physical Sciences (Ministry of Education), Institute of Computational Physical Sciences, State Key Laboratory of Surface Physics, and Department of Physics, Fudan University, Shanghai, 200433, China}
\affiliation{Hefei National Laboratory, Hefei 230088, China}

\author{Hongjun Xiang}
\email[Corresponding author: ]{hxiang@fudan.edu.cn}
\affiliation{Key Laboratory of Computational Physical Sciences (Ministry of Education), Institute of Computational Physical Sciences, State Key Laboratory of Surface Physics, and Department of Physics, Fudan University, Shanghai, 200433, China}
\begin{abstract}
Simulating the electric-field switching of multiferroics requires a model that responds simultaneously to evolving atomic and magnetic degrees of freedom. To capture this interplay, we introduce \model{}, a unified potential that learns the total electric dipole directly from atomic structure and magnetic order. Incorporating this learned dipole directly into the spin-lattice energy natively enables fully coupled magnetoelectric dynamics simulations. Validated against dipole benchmarks in \BFO{} and \NII{}, we deploy this framework to drive polarization reversal in orthorhombic YMnO$_3$ and \GMO{}. These simulations explicitly resolve the coupled structural and magnetic evolution, revealing how lattice relaxation and magnetic reordering reinforce each other to stabilize the switched state in YMnO$_3$, while electric bias selects the switching pathway in \GMO{}.
\end{abstract}
\maketitle
\raggedbottom

\par\mbox{\textit{Introduction---}}In multiferroics, the intricate dependence of electric polarization on both structural deformations~\cite{king-smith_theory_1993,resta_macroscopic_1994} and magnetic order~\cite{lu_general_2015} unlocks powerful cross-control capabilities. This coupling allows electric fields to govern magnetic states~\cite{xu2024magnetoelectric_review} and magnetic fields to drive polarization switching, as seen in \GMO{}~\cite{ponet2022gmo,wang2025gmo}. To dynamically simulate these reciprocal responses at finite temperatures, it is essential to employ a microscopic model that continuously tracks the polarization while the lattice and spins evolve simultaneously~\cite{wang_atomistic_2012}.

Microscopic unified polarization models (UPMs)~\cite{xiang2011general,xiang2013unified,lu_general_2015}, as implemented in PASP~\cite{lou2021pasp}, integrate structural and spin contributions, yet their fixed response tensors can lose accuracy as local environments change during switching. Recent machine-learning methods address these challenges independently. Learned polarization models~\cite{zhang_dielectric_2020,ma2025polarization,gastegger_solvent_2021} and electric-field-dependent potentials~\cite{zhang2023fireann,joll2024pnnp,stocco2025dipolar,falletta_unified_2025,martin_general_2026} describe structural polarization without explicit dynamical spins, while magnetic interatomic potentials~\cite{yu2024spingnn,novikov_magnetic_2022,eckhoff_magnetic_2021,yu_complex_2022,domina_spectral_2022,xu_spin-informed_2025,rinaldi_non-collinear_2024,nikolov_data_2021,chapman_machine_2022,yu2024spingnnpp,yang_deep_2024,yuan_equivariant_2024} drive spin--lattice motion but cannot inherently predict dipoles. A practical workaround is to compute spin-induced polarization in post-processing from simulated configurations, as demonstrated by Zhu \emph{et al.} for twisted bilayer \NII{} using SpinGNN++ trajectories and generalized KNB tensors transferred from a reference monolayer~\cite{katsura2005spin_current,xiang2011general,zhu2025moire}. Because the dipole is evaluated after the dynamics, it characterizes the states reached along the trajectory. While effective spin Hamiltonians can describe electric-field-driven switching of spin chirality~\cite{mochizuki2010optical}, the question for spin--lattice dynamics is how to feed the dipole response back into both atomic and spin motion. This requires including the dipole in the field-coupled energy and differentiating that energy with respect to atomic positions and spin directions.

Here, we introduce \model{}, a field-coupled spin--lattice potential that evaluates the zero-electric-field energy and a differentiable total dipole $\mathbf D$ with both structural and magnetic contributions. We couple the applied electric field $\mathbf E$ to the dipole through the energy term $-\mathbf E\cdot\mathbf D$ [Eq.~\eqref{eq:field}]. Differentiating the resulting energy gives the field-dependent atomic forces and tangent spin forces that drive the coupled spin--lattice dynamics. We validate this approach against first-principles dipole benchmarks in \BFO{} and \NII{}, which probe predominantly structural and spin-induced polarization, respectively~\cite{neaton2005bfo,pan2025longrange}. We simulate electric-field switching in orthorhombic YMnO$_3$ at finite temperature and show how lattice relaxation and magnetic reordering reinforce each other. Finally, through simulated magnetic-field cycles and constrained spin--lattice relaxations in \GMO{}, we uncover how electric bias selects the pathway of magnetoelectric polarization reversal.

\begin{figure*}[t]
\centering
\includegraphics[width=0.98\linewidth]{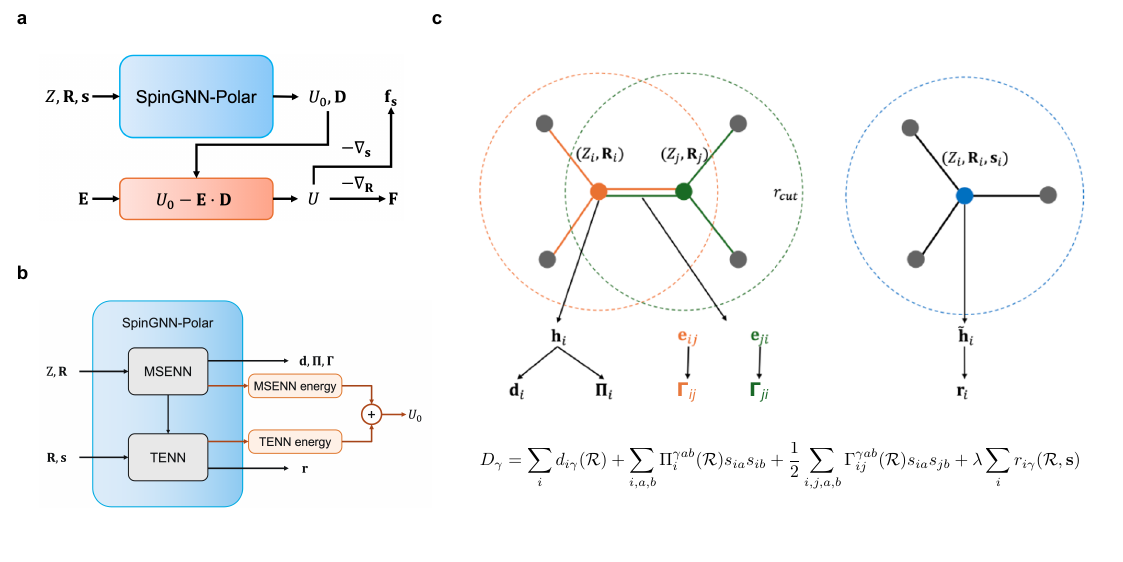}
\caption{\model{} architecture and electric-field coupling. (a) The model predicts the zero-field energy $U_0$ and total dipole $\mathbf D$ from species $Z$, positions $\mathbf R$, and spins $\mathbf s$. Coupling to a uniform field gives $U=U_0-\mathbf E\cdot\mathbf D$, whose derivatives supply atomic forces and tangent spin forces. (b) The energy contributions from the multitask spin equivariant neural network (MSENN) and the time-reversal equivariant neural network (TENN) sum to $U_0$. MSENN combines geometry-dependent coefficients with the spin directions to evaluate magnetic interaction energies. For the dipole, MSENN predicts the structural term and spin tensors, and TENN supplies the optional spin-dependent residual. (c) Local geometric site features yield $\mathbf d_i$ and $\boldsymbol{\Pi}_i$, directed-edge features yield $\boldsymbol\Gamma_{ij}$ and $\boldsymbol\Gamma_{ji}$, and spin-dependent site features yield $\mathbf r_i$. The displayed expression schematically summarizes Eq.~\eqref{eq:dipole}; its symbols and full periodic formulation are defined in the accompanying text.}
\label{fig:framework}
\end{figure*}

\par\mbox{\textit{Model and field coupling---}}The energy backbone follows SpinGNN++~\cite{yu2024spingnnpp}, with local equivariant geometric representations~\cite{musaelian2023allegro,batzner_e3-equivariant_2022,batatia_mace_2022}. Figure~\ref{fig:framework} summarizes the dipole architecture. Let $\mathcal R$ denote species $Z$, Cartesian positions $\mathbf R=\{\mathbf R_i\}$, and the periodic cell. Magnetic sites carry unit spin directions $\mathbf s_i$; nonmagnetic sites have zero spin. The total dipole, including both ionic and electronic contributions, is
\begin{align}
D_\gamma={}&\sum_i d_{i\gamma}(\mathcal R)
+\sum_{i,a,b}\Pi_i^{\gamma ab}(\mathcal R)s_{ia}s_{ib}\nonumber\\
&+\frac12\sum_{(i,j,\mathbf n)\in\mathcal E}\sum_{a,b}
\Gamma_{ij\mathbf n}^{\gamma ab}(\mathcal R)s_{ia}s_{jb}
+\lambda\sum_i r_{i\gamma}(\mathcal R,\mathbf s).
\label{eq:dipole}
\end{align}
Here $\gamma,a,b\in\{x,y,z\}$ are Cartesian indices for the dipole and two spin components, respectively. The directed periodic graph $\mathcal E$ contains sites $i,j$ and integer cell shifts $\mathbf n$; $1/2$ compensates for double counting. Geometry determines the structural vectors $\mathbf d_i$, single-site tensors $\boldsymbol\Pi_i$, and pair tensors $\boldsymbol\Gamma_{ij\mathbf n}$. The single-site tensors are symmetric and trace-free in the spin indices. The optional polar residual $\mathbf r_i(\mathcal R,\mathbf s)$ is even under global spin reversal and adds flexibility beyond the explicit quadratic expansion. Its multiplier $\lambda$ is separate from the loss weights.

At fixed geometry, a change in spin order alters the spin contractions and residual. Atomic motion changes both the structural dipole and the spin--polarization tensors. The dipole derivatives with respect to positions and spin directions then feed these changes back into the field-driven dynamics.

This expansion retains the microscopic single-site and pair-spin structure~\cite{xiang2011general,xiang2013unified}. Its antisymmetric pair-spin contraction gives $\mathbf M_{ij\mathbf n}(\mathcal R)(\mathbf s_i\times\mathbf s_j)$, where $\mathbf M_{ij\mathbf n}$ is a geometry-dependent gKNB coupling matrix; the symmetric part permits spin-dot-product and anisotropic bilinear terms. Total-dipole supervision constrains the cell sum, not a unique atomic partition.

\begin{samepage}
The uniform electric field couples directly to the configuration-dependent dipole learned from zero-field DFT, giving the potential
\begin{equation}
U(\mathcal R,\mathbf s;\mathbf E)
=U_0(\mathcal R,\mathbf s)-\mathbf E\cdot\mathbf D(\mathcal R,\mathbf s),
\label{eq:field}
\end{equation}
\end{samepage}
where $U_0$ is the zero-electric-field spin--lattice energy. At fixed atomic positions and spin directions, the potential depends linearly on the applied electric field and omits the field-induced electronic polarization. Derivatives of $U$ with respect to atomic positions and spin directions determine the atomic forces and tangent spin forces, respectively. Because $\mathbf D$ depends on spin directions, $-\mathbf E\cdot\mathbf D$ contributes to the tangent spin forces and allows the electric field to drive magnetic-domain switching. The polarization is $\mathbf P=\mathbf D/V$, where $V$ is the instantaneous simulation cell volume. We perform coupled spin--lattice dynamics in LAMMPS~\cite{plimpton_fast_1995,thompson_lammps_2022,tranchida_massively_2018}. We fit the potentials to reference energies, atomic forces, tangent spin forces, stresses, and total dipoles. See the Supplemental Material~\cite{supplemental} for details.

\par
\begin{figure}[!tbp]
\centering
\includegraphics[width=0.98\linewidth]{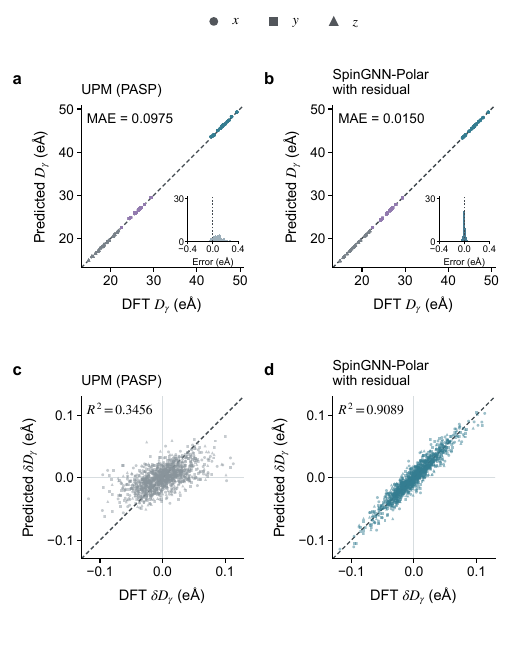}
\caption{Dipole accuracy in \BFO{}. (a),(b) Total-dipole parity for UPM and the residual-enabled model, respectively; insets show prediction errors. (c),(d) Spin-induced dipole changes at fixed geometry, $\delta D_\gamma=D_\gamma-\langle D_\gamma\rangle$, for UPM and the residual-enabled model. For each geometry, DFT and model means over 20 spin states are subtracted separately. Panels (c) and (d) pool the centered pairs from all 20 geometries. Point shapes mark Cartesian components. Each panel contains 1,200 component pairs. Dashed lines indicate agreement with DFT; axes are shared within each row. Errors are in $e\text{\AA}$ per whole cell. The full four-model comparison is provided in the Supplemental Material~\cite{supplemental}.}
\label{fig:accuracy}
\end{figure}

\mbox{\textit{Accuracy of dipole predictions---}}The \BFO{} benchmark probes a large structural polarization and smaller spin-dependent changes~\cite{neaton2005bfo,ravindran2006bfo}. The residual-enabled potential improves total-dipole predictions over the UPM baseline in PASP [Fig.~\ref{fig:accuracy}(a),(b)]. This UPM uses Born effective charge tensors for internal displacements and clamped-ion piezoelectric tensors for homogeneous strain. Its spin-dependent terms describe single sites and nearest-neighbor Fe--Fe pairs. All UPM parameters were fixed before testing. Tables~S1 and S2 in the Supplemental Material~\cite{supplemental} report dipole, energy, and force errors for the models compared here.

To isolate the response to spin order, we subtract the dipole mean over 20 spin states at each geometry, separately for DFT and each model. The resulting MAE decreases from $0.0194~e\text{\AA}$ for UPM to $0.0075~e\text{\AA}$ for the residual-enabled potential [Fig.~\ref{fig:accuracy}(c),(d)], with lower errors at each of the 20 geometries. This comparison tests whether the dipole can follow magnetic reordering at fixed atomic positions, the spin dependence that enters the field coupling in Eq.~\eqref{eq:field}. The comparison uses common dipole labels, with integer-branch checks informed by the fixed response coefficients~\cite{supplemental}.

We also tested \NII{}, whose polarization is induced by noncollinear magnetic order~\cite{pan2025longrange}. The UPM for \NII{} uses fixed Born effective charges for atomic displacements and generalized spin-current tensors for spin pairs in the first three neighbor shells. The learned model reduces the total-dipole error on the 400-configuration test set (Table~S3 in the Supplemental Material~\cite{supplemental}). Together, the benchmarks test spin-dependent dipole predictions in the presence of a large structural polarization in \BFO{} and when magnetic order is the main source of polarization in \NII{}.

\par
\begin{figure*}[t]
\centering
\includegraphics[width=0.98\linewidth]{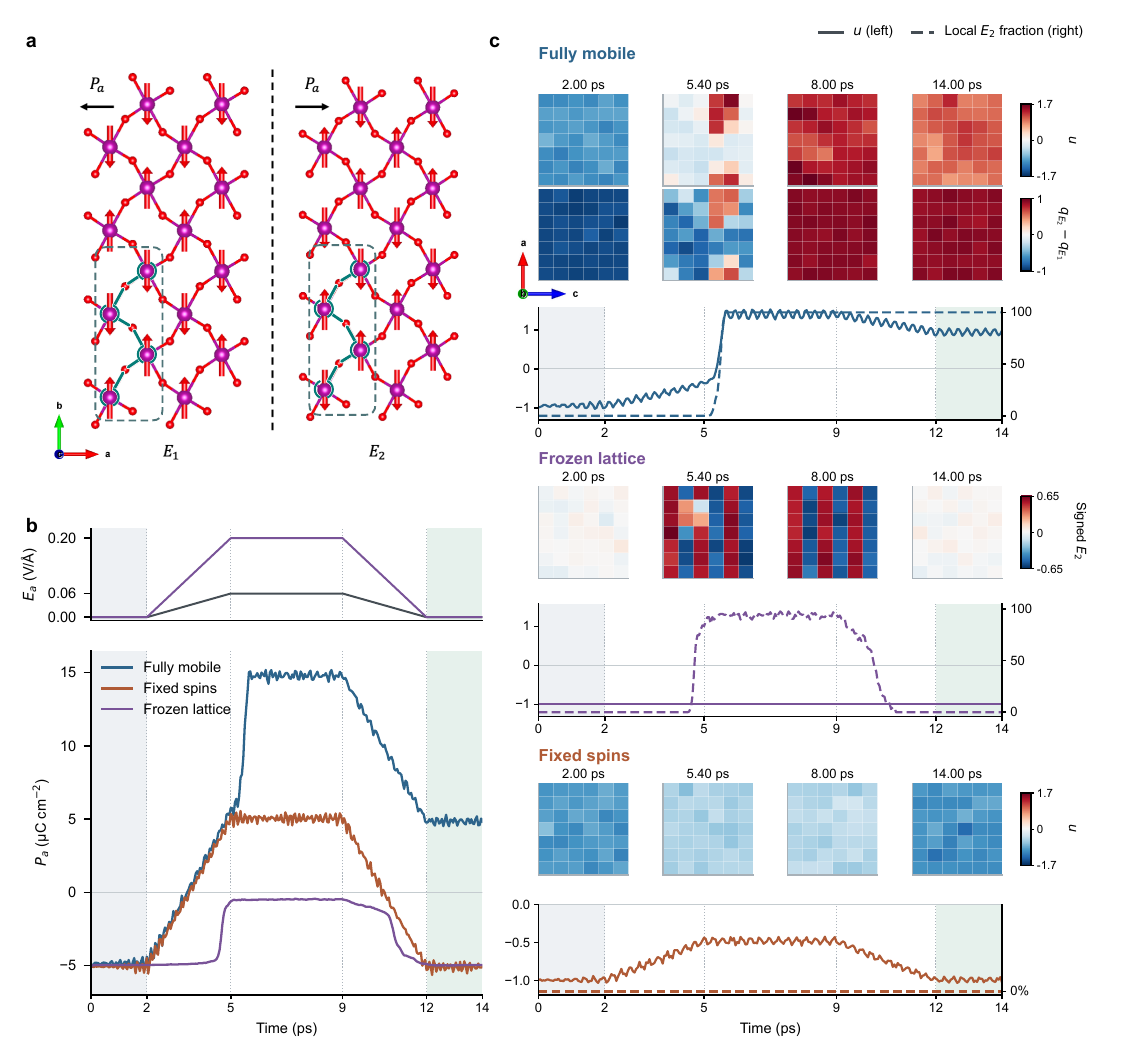}
\caption{Electric-field-driven switching in orthorhombic YMnO$_3$. (a) Mn--O motifs for the $E_1$ and $E_2$ states, each shown for a single layer viewed along $c$. In both states, the spin pattern reverses in the adjacent Mn layer. The dashed outlines mark matching four-Mn segments and the teal lines trace the Mn--O--Mn zigzag paths along $b$. Black arrows indicate $P_a$. (b) Applied field and polarization for the matched fully mobile and fixed-spin trajectories ($0.06~\mathrm{V}\,\text{\AA}^{-1}$ peak field) and the frozen-lattice trajectory ($0.20~\mathrm{V}\,\text{\AA}^{-1}$). The frozen-lattice trajectory starts at $t=0$. (c) The maps average three magnetic cells along $b$, with $c$ horizontal and $a$ vertical. They show $u$ and $q_{E_2}-q_{E_1}$ (fully mobile), a signed $E_2$ projection (frozen-lattice control), and $u$ (fixed-spin control). The distortion $u$ is the normalized projection onto the reference displacement pattern, with $u<0$ on the initial side. The amplitude $q_{E_\nu}$ measures local $E_\nu$ order. Solid lines give the supercell $u$ (left). Dashed lines give the percentage of cells with $q_{E_2}>q_{E_1}$ (right). See the Supplemental Material~\cite{supplemental} for the projections.}
\label{fig:ymo_dynamics}
\end{figure*}

\mbox{\textit{Orthorhombic YMnO$_3$ dynamics---}}First-principles calculations favor $E$-type antiferromagnetism among collinear orders in orthorhombic YMnO$_3$~\cite{picozzi2006stabilization}. Model calculations and first-principles analyses link the $E$-type zigzag spin order to ferroelectricity in orthorhombic manganites~\cite{sergienko2006ferroelectricity,yamauchi2008magnetically}. Synchrotron diffraction in YMnO$_3$ resolves the exchange-striction distortions associated with polarization along $a$~\cite{okuyama2011ymno3}. Figure~\ref{fig:ymo_dynamics}(a) shows the $E_1$ and $E_2$ patterns associated with opposite $P_a$. Previous first-principles calculations examined the polarization-switching path between these two states~\cite{lee2013ymno3switching}. Starting from $E_1$ in a 5040-atom supercell at $20~\mathrm K$, we ramped the electric field along $+a$ to $0.06~\mathrm{V}\,\text{\AA}^{-1}$, held it there, and ramped it back to zero [Fig.~\ref{fig:ymo_dynamics}(b)].

In the fully mobile simulations, the electric field reverses the polarization and switches the antiferromagnetic domain from $E_1$ to $E_2$. The supercell polar distortion $u$ reverses before $E_2$ dominates most magnetic cells (Table~S6 of the Supplemental Material~\cite{supplemental}). At $5.40~\mathrm{ps}$, the local distortion has already reversed in 47 of 126 magnetic cells, whereas $E_2$ dominates only 27 [Fig.~\ref{fig:ymo_dynamics}(c)]. During the field hold, more magnetic cells adopt $E_2$ order and the reversed polar distortion grows. Both the reversed distortion and magnetic order persist for the subsequent $2~\mathrm{ps}$ at zero field, with a mean $P_a$ of $+4.85~\mathrm{\mu C\,cm^{-2}}$ compared with $-4.84~\mathrm{\mu C\,cm^{-2}}$ before the ramp.

To test whether retaining the switched state requires cooperative spin--lattice motion, we ran fixed-spin and frozen-lattice controls. With the spins fixed, the same field ramp weakens the initial polar distortion and temporarily reverses $P_a$. However, the supercell distortion $u$ remains negative, and $P_a$ reverts to its initial sign upon field removal. Under this ramp, magnetic reordering enables the lattice to reach the reversed distortion. Conversely, freezing the lattice reveals the reciprocal feedback. At a higher peak field of $0.20~\mathrm{V}\,\text{\AA}^{-1}$, local $E_2$ order develops with alternating orientations in successive $ab$ planes, leaving little net $E_2$ order in the supercell [Fig.~\ref{fig:ymo_dynamics}(c)]. This alternating pattern disappears during the ramp-down, and the trajectory shown recovers the $E_1$ state after field removal. Together, the two controls show how magnetic reordering deepens the reversed polar distortion and how lattice relaxation helps stabilize the uniform $E_2$ domain.

\begin{figure*}[t]
\centering
\includegraphics[width=0.98\linewidth]{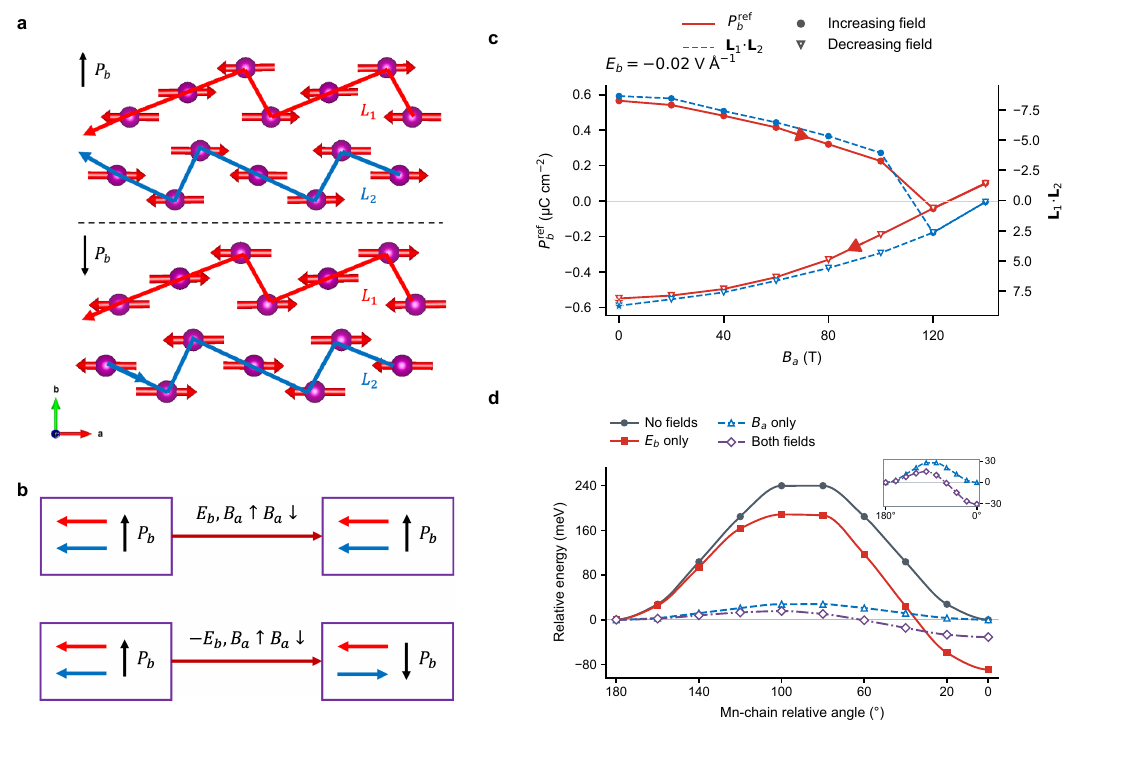}
\caption{Magnetoelectric switching in \GMO{}. (a) Symmetry-related polar and magnetic configurations. (b) Schematic $B_a$ cycles for opposite signs of $E_b$, with magnetic states shown modulo a half-cell translation along $a$. (c) Negative-bias cycle. The red curve shows $P_b^{\mathrm{ref}}=P_b-C_-$ (left axis), where $C_-=-1.5123~\mathrm{\mu C\,cm^{-2}}$ centers the endpoint means about zero. The blue curve shows $\mathbf L_1\cdot\mathbf L_2$ (inverted right axis) in $(\mu_{\mathrm B}/\mathrm{Mn})^2$. Circles and triangles mark increasing and decreasing $B_a$, respectively. Stars mark the final zero-magnetic-field hold. Each point averages the last $5~\mathrm{ps}$ of a hold. (d) Relative total energy (meV) of the 512-atom supercell at ten constrained Mn-chain angles, referenced to $180^\circ$ for each curve. When applied, $E_b=-0.02~\mathrm{V}\,\text{\AA}^{-1}$ and $B_a=120~\mathrm T$. The inset magnifies the two profiles at $120~\mathrm T$. Lines in (d) guide the eye.}
\label{fig:gmo}
\end{figure*}

\par\mbox{\textit{\textup{\GMO{}} dynamics---}}Exchange striction couples the polarization along the $b$ axis to the relative orientation of two antiferromagnetic Mn chains~\cite{ponet2022gmo}. The electric-field polarity can select whether a magnetic-field cycle returns the system to its original polarization or switches it to the opposite branch~\cite{wang2025gmo}. For this application, we trained a separate \model{} potential on first-principles \GMO{} data, using distinct energy/force and dipole training sets~\cite{supplemental}. We examined these contrasting paths by cycling the magnetic field along $a$ under opposite electric fields along $b$ [Fig.~\ref{fig:gmo}(a),(b)]. The target temperature was $15~\mathrm K$. We held $E_b=\pm0.02~\mathrm{V}\,\text{\AA}^{-1}$ throughout each magnetic-field cycle, including the final zero-magnetic-field hold. The magnetic field followed $B_a=0\to140\to0~\mathrm T$ in $20~\mathrm T$ increments, with $10~\mathrm{ps}$ at each hold. The final $5~\mathrm{ps}$ of each hold are averaged to compare $P_b$ with $\mathbf L_1\cdot\mathbf L_2$ along the increasing- and decreasing-field branches. Under negative electric field, one Mn chain reversed while the other largely retained its orientation, and $P_b^{\mathrm{ref}}$ changed sign [Fig.~\ref{fig:gmo}(c)]. The zero-magnetic-field endpoint means give $\Delta P_b=-1.1320~\mathrm{\mu C\,cm^{-2}}$. Under positive electric field, both chain-order vectors reversed and the polarization returned close to its initial value (Fig.~S3 and Table~S8 of the Supplemental Material~\cite{supplemental}).

In the exchange-striction picture of \GMO{}~\cite{lee2013gmo,dai_multiple-valued_2020}, the Mn-chain contribution follows $P_b^{\mathrm{ex}}\propto\mathbf L_1\cdot\mathbf L_2$~\cite{ponet2022gmo,wang2025gmo}, with a negative correlation in our sublattice convention. Reversing one chain changes the sign of this product, and reversing both preserves it. The two return paths are qualitatively consistent with reported electric-field-assisted pathway selection~\cite{wang2025gmo,ryzhkov_highly_2026}. To compare with dynamics, we used the same \model{} potential to relax the atoms and spins at prescribed local Mn-chain angles in a fixed 512-atom cell [Fig.~\ref{fig:gmo}(d)]. A magnetic field of $120~\mathrm T$ alone lowers the profile maximum above $180^\circ$ from about $240$ to $28~\mathrm{meV}$. At $120~\mathrm T$, negative electric bias favors $0^\circ$ over $180^\circ$ by about $31~\mathrm{meV}$. Electric bias alone leaves a maximum of about $189~\mathrm{meV}$, consistent with the absence of a sustained switch in the $170~\mathrm{ps}$ control at $B_a=0$ (see the Supplemental Material~\cite{supplemental}).

\par In conclusion, \model{} supplies atomic forces and tangent spin forces from a single field-coupled potential, which we use for both dynamics and constrained relaxation. Its dipole predictions improve on the selected fixed-parameter baselines in \BFO{} and \NII{}. In orthorhombic YMnO$_3$, we simulate electric-field-driven polarization reversal and antiferromagnetic-domain switching, with the switched state retained during the zero-electric-field hold. The supercell polar distortion reverses before $E_2$ order dominates most magnetic cells, and magnetic reordering enables further lattice distortion that helps stabilize the switched state. In \GMO{}, the simulations capture how electric bias controls whether polarization reverses during a magnetic-field cycle. Constrained relaxations with the same potential show that the magnetic field lowers the peak of the constrained Mn-chain energy profile and that the electric bias favors one polar endpoint. \model{} successfully captures polarization in both type-I and type-II multiferroics, as demonstrated by the dipole benchmarks in \BFO{} and \NII{}, and the polarization-switching simulations in orthorhombic YMnO$_3$ and \GMO{}. This framework provides a powerful tool to investigate how coupled spin and lattice motion dictates the response of polar and magnetic domain walls to electric fields.

\par\mbox{\textit{Acknowledgments---}}We acknowledge financial support from the National Key R\&D Program of China (Grant No. 2022YFA1402901), the National Natural Science Foundation of China (NSFC, Grant No. 12188101), the Shanghai Science and Technology Program (No. 23JC1400900), the Guangdong Major Project of Basic and Applied Basic Research (Future Functional Materials under Extreme Conditions, Grant No. 2021B0301030005), the Shanghai Pilot Program for Basic Research at Fudan University (No. 23TQ017), the robotic AI-Scientist platform of the Chinese Academy of Sciences, and the New Cornerstone Science Foundation.
\nocite{blochl_projector_1994,dudarev_electron-energy-loss_1998,grimme_consistent_2010,kresse_efficiency_1996,kresse_ultrasoft_1999,liechtenstein_density-functional_1995,ma_constrained_2015,mentink_stable_2010,perdew_generalized_1996,perdew_restoring_2008}
\bibliography{refs}
\end{document}